\documentclass[%
 reprint,
 aps,
]{revtex4-2}

\usepackage{graphicx}%
\usepackage{dcolumn}%
\usepackage{bm}%
\usepackage{xr-hyper}%
\usepackage{hyperref}%
\usepackage{amsmath,amssymb}
\usepackage[american]{babel}
\usepackage{fontspec}
\usepackage{setspace}
\usepackage{xcolor}
\usepackage{subcaption}
\usepackage{float}
\usepackage{verbatim}
\usepackage{url}
\usepackage{booktabs}
\usepackage{makecell}
\usepackage{xspace}

\hypersetup{colorlinks=true,linkcolor=blue,citecolor=blue,urlcolor=blue,filecolor=blue,runcolor=blue,pdfborder={0 0 0}   }
\usepackage{ragged2e}

\makeatletter
\long\def\@makecaption#1#2{%
  \par
  \vskip\abovecaptionskip
  \begingroup
  \small
  \justifying
  #1. #2\par
  \endgroup
  \vskip\belowcaptionskip
}
\makeatother

\begin{document}
\title{Fisher Information Geometry and Scaling of Flocking Transitions}
\author{Yuewei Du$^{1}$}
\author{Bing Yang$^{2}$}
\author{Fanlong Meng$^{3,4}$} \email{fanlong.meng@itp.ac.cn}
\author{Weikang Wang$^{3,4}$} \email{wangwk@itp.ac.cn}

\affiliation{$^{1}$Department of Physics, Imperial College London, London, United Kingdom}
\affiliation{$^{2}$ Zhejiang Key Laboratory of Micro-Nano Quantum Chips and Quantum Control, School of Physics, Zhejiang University, China}
\affiliation{$^{3}$Institute of Theoretical Physics, Chinese Academy of Sciences, Beijing, China}
\affiliation{$^{4}$School of Physical Sciences, University of Chinese Academy of Sciences, Beijing, China}

\begin{abstract}
Characterizing nonequilibrium phase transitions is challenging without equilibrium Boltzmann weights or predefined order parameters. Here we show that the Fisher 
information matrix (FIM) provides a model-free geometric framework 
for nonequilibrium criticality. Applied to pseudo-continuous and 
discontinuous active flocking transitions, the FIM locates critical 
manifolds as a generalized susceptibility, and its eigenstructure identifies directions of maximal and minimal statistical distinguishability in parameter space. For discontinuous transitions, the FIM peak stems from switching between coexisting phases and scales as $N^2$, as verified in the 
$q$-state Potts model. This framework can be easily extended to other nonequilibrium systems.
\end{abstract}
\maketitle

\newcounter{temp}
\setcounter{temp}{1}

Diverse self-organized collective phenomena emerge through nonequilibrium phase transitions across active matter, driven transport, and biological systems, where continuous energy input breaks detailed balance and violates the fluctuation-dissipation theorem (FDT) \cite{marchetti2013hydrodynamics}. Such emergent phases arise from  microscopic irreversibility with no equilibrium counterpart, from motility-induced phase 
separation~\cite{cates2015motility} and active nematics \cite{doostmohammadi2018active}, to true long-range polar order evading the Mermin-Wagner theorem~\cite{vicsek1995novel, 
toner1995long}. Partly due to the breakdown of FDT, characterizing criticality in such far-from-equilibrium systems remains challenging even for minimal models: in the Vicsek model, the 
flocking transition was initially believed to be 
continuous~\cite{vicsek1995novel}, but later argued to be 
discontinuous~\cite{gregoire2004onset, chate2008collective}, with 
the debate further complicated by finite-size and boundary-condition artifacts~\cite{baglietto2009nature, baglietto2008finite} and noise-dependent transition order~\cite{aldana2007phase, chate2007comment}. Stochastic hydrodynamic theories have successfully recast it as a liquid--gas 
transition~\cite{solon2015phase}, but such approaches rely on 
model-specific assumptions that limit their generality to arbitrary driven systems.

Information geometry addresses this by representing thermodynamic systems as Riemannian manifolds that endow the statistical space with the notion of distance \cite{ruppeiner1979thermodynamics, janyszek1989riemannian,ruppeiner1995riemannian, kim2021information, brody1995geometrical}. For a stochastic system described by a set of random variables $\boldsymbol{x}$ and control parameters $\boldsymbol{\mu}$, the FIM measures the amount of information the random variable carries about the parameters \cite{amari2000methods, crooks2007measuring, brody1995geometrical}
\begin{equation}
    G_{ij}=\int ~p(\boldsymbol{x}|\boldsymbol{\mu})\frac{\partial \ln p(\boldsymbol{x}|\boldsymbol{\mu})}{\partial \mu_i}\frac{\partial \ln p(\boldsymbol{x}|\boldsymbol{\mu})}{\partial \mu_j} \mathrm{d}\boldsymbol{x} 
    \label{Eq:fim_definition}
\end{equation}
In equilibrium Gibbs ensembles, FIM is equivalent to the thermodynamic metric tensor $g_{ij}=\frac{\partial^2 \ln Z}{\partial\mu_i\partial\mu_j}$, serving as a generalized susceptibility that quantifies the response of the system to parameter variations \cite{hidalgo2014information}. Requiring only the probability distribution function (PDF) $p(\boldsymbol{x}|\boldsymbol{\mu})$ rather than a Hamiltonian or partition function, the FIM applies directly out of equilibrium and diagnoses transitions without prior knowledge of an order parameter~\cite{prokopenko2011relating}. While previous work has applied FIM to understand the onset of phase transitions in equilibrium \cite{janke2004information,prokopenko2011relating} and non-equilibrium systems \cite{crosato2018thermodynamics, har2016information}, they have largely focused on diagonal components; how the full FIM eigenstructure, which underlies emergent behavior via parameter space compression \cite{machta2013parameter}, captures far-from-equilibrium phase transitions remains unexplored.

In this Letter, we show that the FIM provides a model-free geometric and scaling framework for nonequilibrium phase transitions directly from configuration sampling. Investigating both a pseudo-continuous flocking transition 
(standard Vicsek model) and a discontinuous variant, we find that the FIM locates critical manifolds, with its leading eigenvector nearly 
orthogonal to them throughout parameter space. By analyzing the FIM of a phase coexistence mixture, we further show that the FIM for the discontinuous transition scales as $ N^2$, verified in an analytically tractable complete-graph Potts benchmark.

\begin{figure*}[!htbp]
    \includegraphics[width=\linewidth]{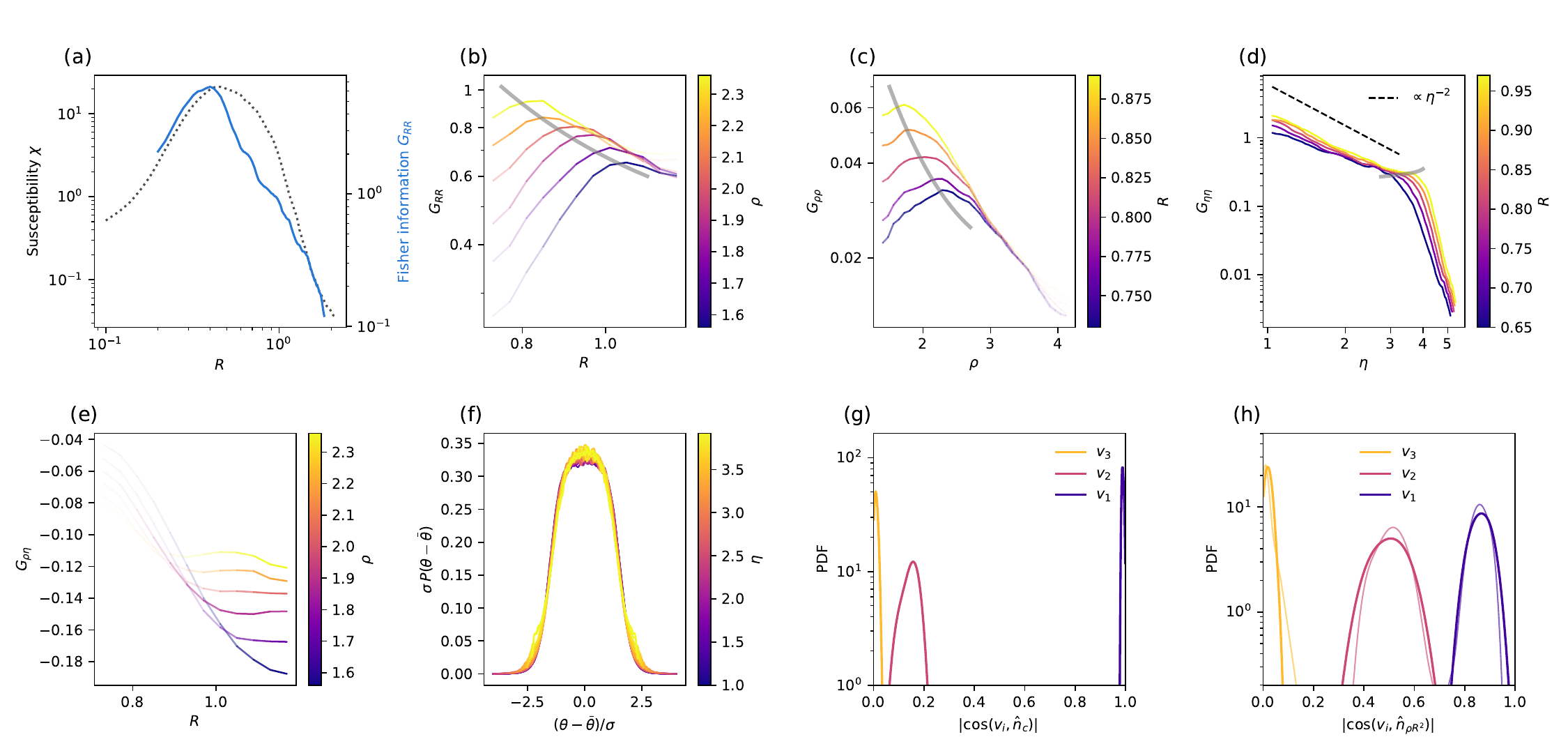}
\caption{Fisher information analysis of Model I in three-parameter 
space $(R,\rho,\eta)$.
(a) Diagonal component $G_{RR}$ (solid) and the susceptibility (dotted) as functions of $R$: both peak near criticality $R_c$.
(b) $G_{RR}$ for varying $\rho$: the peak 
position $R_c$ decreases as $\rho$ increases, tracing 
the critical line (gray guide line).
(c) $G_{\rho\rho}$ for varying $R$: the peak 
position $\rho_c$ likewise decreases with increasing $R$.
(d) $G_{\eta\eta}$ for varying $R$: 
$G_{\eta\eta}$ decreases monotonically with a kink at $\eta_c$, whose 
position increases with $R$. Deep in the ordered phase ($\eta \ll 
\eta_c$), $G_{\eta\eta} \propto \eta^{-2}$ (dashed line).
(e) Off-diagonal component $G_{\rho\eta}$ exhibits a kink near $R_c$.
(f) Rescaled angular distribution $\sigma P(\theta-\bar\theta)$ versus 
$(\theta-\bar\theta)/\sigma$, where $\sigma$ is the standard deviation: 
curves at different $\eta$ collapse onto a single scaling function in 
the ordered phase, consistent with the $\eta^{-2}$ scaling in~(d).
(g),(h) PDF of $|\cos(v_i,\hat{n})|$ for 
the three eigenvectors $v_i$ of the FIM, ordered by decreasing 
eigenvalue ($v_1$ largest, $v_3$ smallest), measured 
with respect to (g) the local normal $\hat{n}_c$ to the critical surface 
and (h) the normal $\hat{n}_{\rho R^2}$ to a surface of constant 
$\rho R^2$ (the mean neighbor count).
Bright curves: samples on the critical surface; light curves: samples away from the critical 
surface. In (g), the PDF for $v_1$ peaks near $|\cos|=1$ and $v_3$ near $|\cos|=0$ on 
the critical surface. In (h), the PDF for $v_3$ with respect to $\hat{n}_{\rho R^2}$
remains sharply peaked near $|\cos|=0$ regardless of distance from the critical surface, showing that $v_3 \perp \hat{n}_{\rho R^2}$ holds across the parameter space.}
\label{fig:fig_1}
\end{figure*}

\begin{figure*}[!htbp]
    \includegraphics[width=\linewidth]{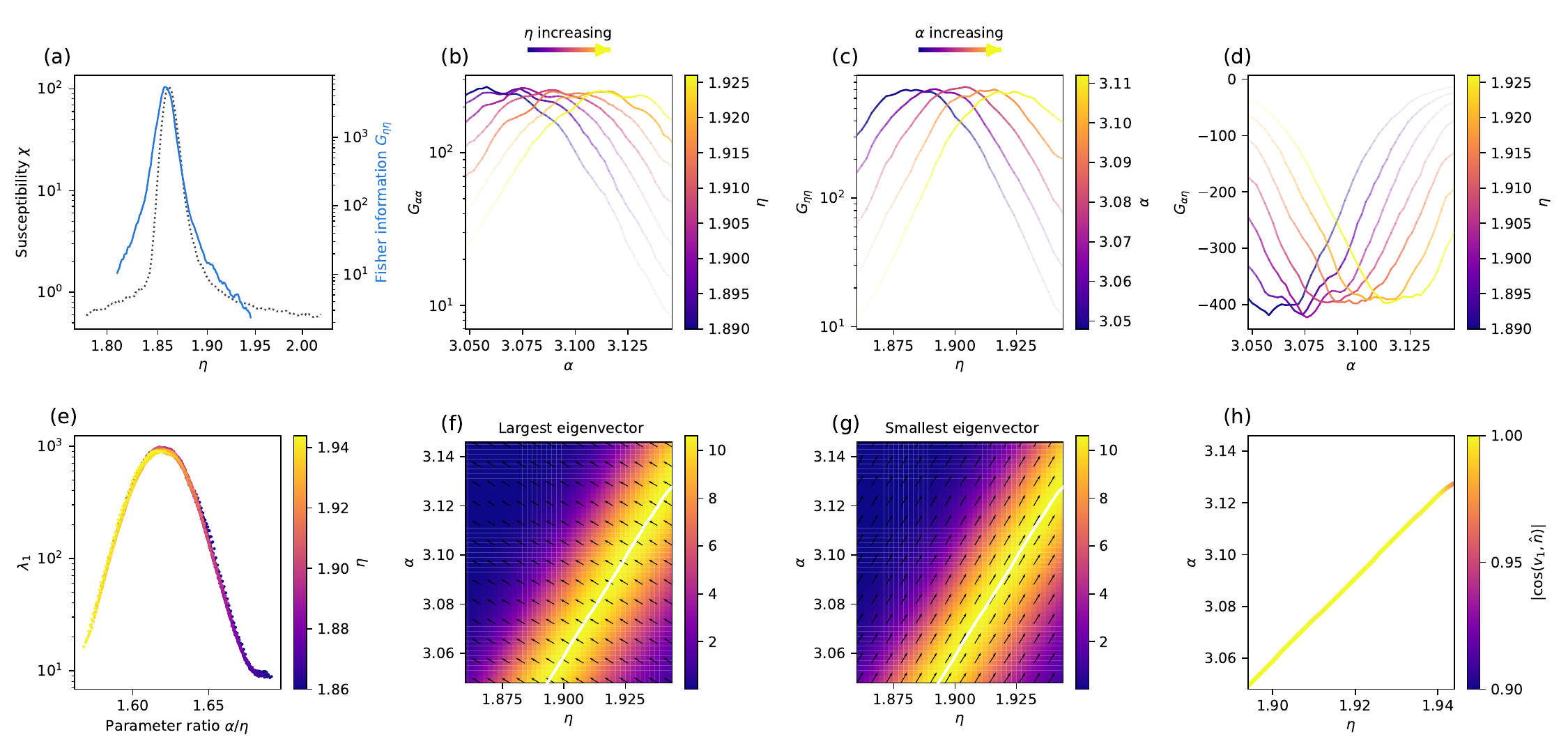}
 \caption{Fisher information analysis of Model II in two-parameter space $(\alpha,\eta)$. (a) $G_{\eta\eta}$ (solid) and susceptibility $\chi$ (dotted) as functions of $\eta$: both peak near the critical point. (b)--(d) Diagonal components $G_{\alpha\alpha}$, $G_{\eta\eta}$ and 
off-diagonal component $G_{\alpha\eta}$ as functions of $\alpha$: 
colored arrows indicate the drift of the peak position as the 
complementary parameter increases.
(e) Largest eigenvalue $\lambda_1$ as a function of the parameter ratio $\alpha/\eta$: 
curves computed at different values of $\eta$ collapse onto a single 
master curve.
(f) Largest eigenvector $v_1$ (arrows) in the 
$(\alpha,\eta)$ plane is nearly orthogonal to the critical line (white 
solid curve), located by the susceptibility $\chi$ (heatmap).
(g) Smallest eigenvector $v_2$ (arrows) is nearly parallel 
to the critical line.
(h) Quantification of the orthogonality: $|\cos(v_1,\hat{n})|$, 
the alignment between $v_1$ and the local normal $\hat{n}$ to 
the critical line, is close to unity across the parameter space.}
\label{fig:fig_2}
\end{figure*}

\begin{figure*}[!htbp]
    \includegraphics[width=\linewidth]{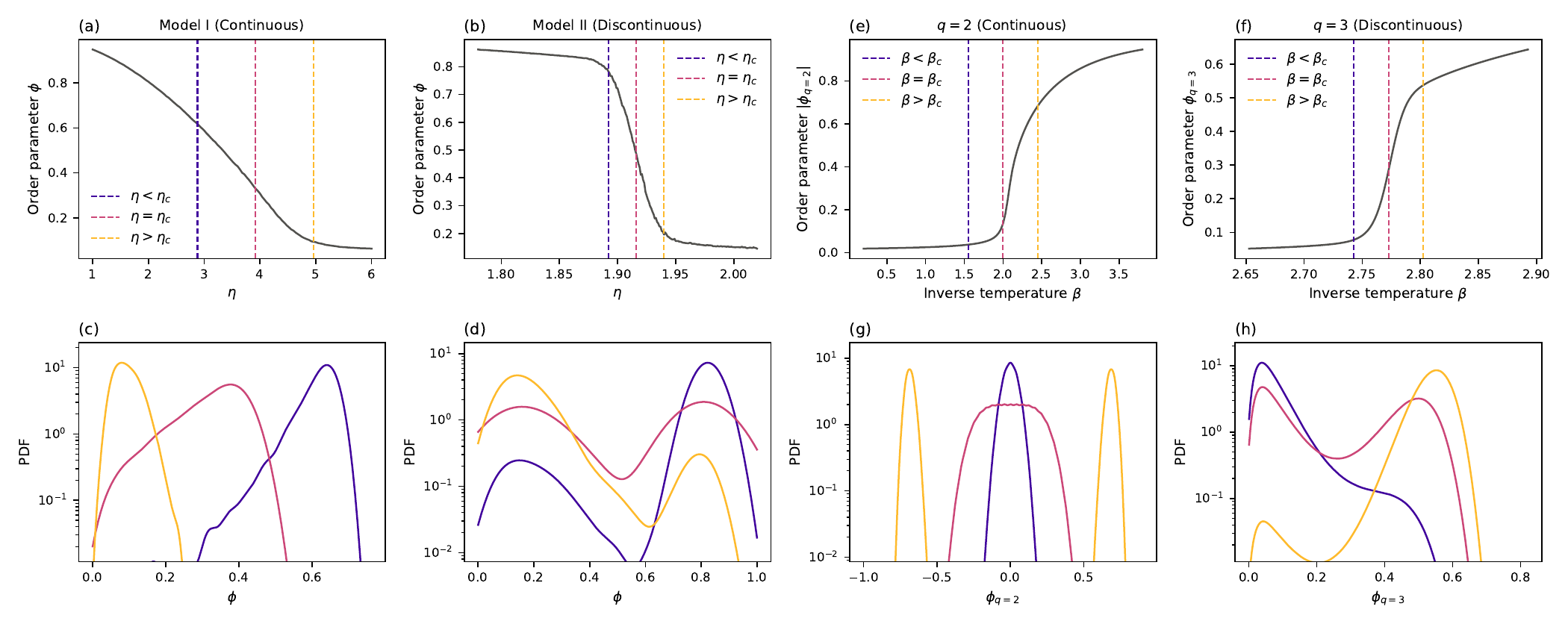}
\caption{Order parameter and its probability distribution for systems 
with continuous (Model I, $q=2$ Potts) and discontinuous (Model II, 
$q=3$ Potts) transitions. Top row: Order parameter versus control parameter for each model;
dashed vertical lines mark representative values below, at, and above
the critical point. Bottom row: Corresponding probability density functions (PDFs).
For continuous transitions [(c)(g)], the PDFs are unimodal except for $q=2$ above 
$\beta_c$, where the $\mathbb{Z}_2$ symmetry $\phi\to-\phi$ 
produces two symmetric peaks.
For discontinuous transitions [(d)(h)], the PDFs are bimodal throughout, 
with peaks corresponding to the disordered and ordered phases; the 
relative weights of the two peaks shift across criticality and are 
nearly equal at $\beta_c$.
The order parameter of the $q$-state complete-graph Potts model is 
defined as $\phi_{q=2}=(N_1-N_2)/N$ and 
$\phi_{q=3}=(3\max_a N_a / N - 1)/2$, where $N_a$ is the population 
of color $a$.}
\label{fig:fig_3}
\end{figure*}

\begin{figure*}[!htbp]
    \includegraphics[width=\linewidth]{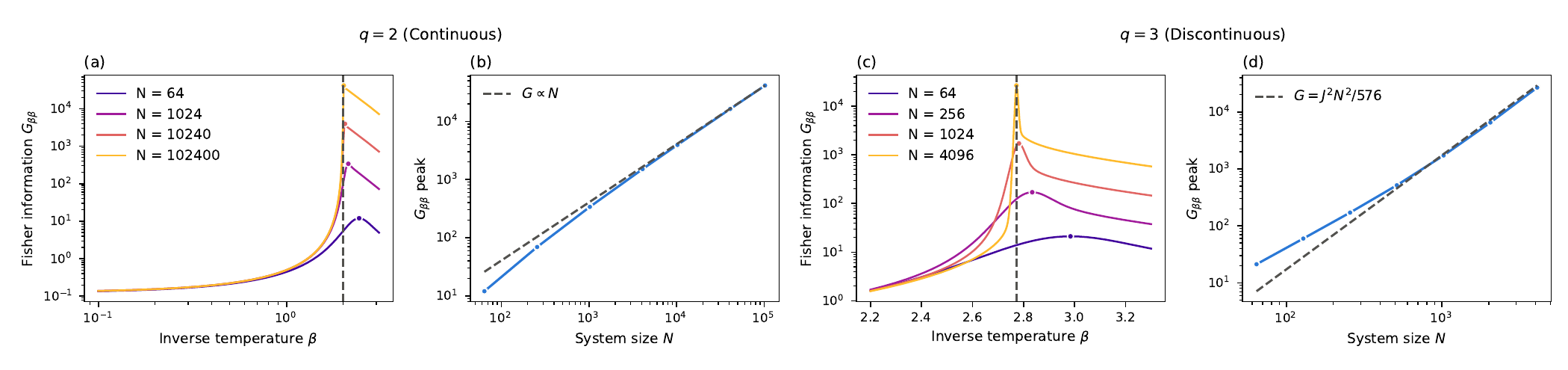}
\caption{FIM distinguishes continuous from discontinuous transitions 
in the $q$-state complete-graph Potts model via finite-size scaling.
(a),(b) $q=2$ (continuous transition): (a) $G_{\beta\beta} = 
\mathrm{Var}(H)$ for several system sizes $N$; the vertical dashed line marks the 
analytical critical point $\beta_c = 2$. (b) Peak value $G_{\max} 
\propto N$, the scaling expected for a continuous transition.
(c),(d) $q=3$ (discontinuous transition): (c) $G_{\beta\beta}$ for 
several system sizes; vertical dashed line marks $\beta_c = 4\ln 2$. 
(d) $G_{\max} \propto N^2$ (dashed line: analytical prediction 
$G_{\max} = J^2 N^2/576$, derived in the Supplemental Material), 
the scaling characteristic of a discontinuous transition.
Coupling strength $J=1$ throughout.}
\label{fig:fig_4}
\end{figure*}

The original Vicsek model (\textit{Model I}) consists of $N$ particles moving at constant speed $v_0$ in a periodic box $L \times L$. At each timestep, each particle adopts the average heading of neighbors within radius $R$, perturbed by scalar noise of amplitude $\eta$. The polar order parameter $\phi = N^{-1}|\sum_j e^{i\theta_j}|$ measures the degree of collective alignment, and the system undergoes a pseudo-continuous thermodynamic transition \cite{vicsek1995novel}. We explore the FIM in the parameter space $(R, \rho, \eta)$, with density $\rho = N/L^2$, and benchmark it 
against known measures including susceptibility $\chi = N(\langle\phi^2\rangle - \langle\phi\rangle^2)$ [Fig.~\ref{fig:fig_1}(a)], Binder cumulant, 
and order parameter (see Supplemental Material (SM)). Since the steady-state distributions are not analytically tractable, we estimate the FIM from simulated data 
using a nonparametric method \cite{har2016nonparametric}: the distribution $p(\boldsymbol{x}|\boldsymbol{\mu})$ is estimated directly from samples, and 
the finite-difference step in parameter space is optimized to keep the FIM estimate within a prescribed error tolerance. For the Vicsek model, we choose the observable to be the relative heading $ x = \theta - \bar{\theta}$. Full 
simulation and FIM estimation details are given in SM.

Scanning across the full parameter space, 
the peak positions of $G_{RR}$ and $G_{\rho\rho}$ trace out the critical surface 
[Fig.~\ref{fig:fig_1}(b),(c)]: $R_c$ decreases with increasing $\rho$, and $\rho_c$ decreases with increasing $R$, reflecting the cooperative roles of two parameters in driving order. By contrast, $G_{\eta\eta}$ decreases monotonically, with criticality signaled not by a peak but by a kink near $\eta_c$ [Fig.~\ref{fig:fig_1}(d)]. 
This monotonic decay reflects the fact that the ordered phase is more susceptible to noise perturbations than the 
disordered one. Deep in the ordered phase, $G_{\eta\eta} \propto \eta^{-2}$, a consequence of the angular distribution obeying a scaling form [Fig.~\ref{fig:fig_1}(f) and SM Fig.~\ref{fig:scaling_distribution}]. The relative magnitudes of the three diagonal components indicate that $R$ is the most informative control parameter, followed by $\eta$ and then $\rho$. We also analyze the power-law scaling of $G_{RR}$ and $G_{\rho\rho}$ near criticality and estimate the critical exponents (SM Sec.~\ref{power_law_analysis}). For off-diagonal components, their signs and shapes additionally encode the 
coupling and relative dominance between parameters, for example $G_{\rho\eta}$ is negative throughout and exhibits a kink near criticality [Fig.~\ref{fig:fig_1}(e)].

Beyond locating the critical point as a generalized susceptibility, the eigenstructure of the FIM 
encodes the geometry of the critical manifold. 
The largest eigenvector is nearly orthogonal to the critical surface [Fig.~\ref{fig:fig_1}(g)], implying that crossing the critical surface is the most statistically distinguishable direction in parameter space. Conversely, the smallest eigenvector, i.e. the softest direction, aligns with the surface of $\rho R^2 = \text{const}$ which controls the mean number of interacting neighbors, and this holds not only on the critical surface but throughout 
parameter space [Fig.~\ref{fig:fig_1}(h)]. These results show how the FIM eigenstructure provides a decomposition of parameter space into statistically stiff and sloppy directions.

While the FIM has been applied to continuous transitions, its behavior near discontinuous transitions remains unexplored, to our knowledge. We therefore consider a Vicsek-like model introduced by Grégoire and 
Chaté~\cite{gregoire2004onset, chate2008collective} which exhibits a discontinuous transition (\textit{Model II}). The model replaces the scalar noise with a vectorial one and introduces a short-range two-body cohesive 
interaction besides the local alignment
\begin{equation}
    \theta_j^{t+1} = \arg\!\left[\alpha\sum_{k\sim j}e^{i\theta_k^t} 
    + \kappa\sum_{k\sim j}f_{jk}^t\,e^{i\theta_{jk}^t} 
    + \eta\,n_c\,e^{i\xi_j^t}\right],
    \label{eq:chate}
\end{equation}
where $\alpha$ is the alignment strength, $\eta$ the vectorial noise strength, and $\kappa$ controls the cohesive force $f_{jk}$ (see SM for details). This model favors the formation of ordered liquid-like regions propagating as high-density bands coexisting with a gas-like background \cite{chate2008collective}. We analyze the FIM in the two-dimensional parameter space $(\alpha, \eta)$. The diagonal and off-diagonal components 
again trace the critical line [Fig.~\ref{fig:fig_2}(b)--(d)]. FIM eigenstructure likewise resolves the geometry of the critical line for the discontinuous transition, with the largest eigenvector being nearly orthogonal to the critical line throughout 
the parameter space [Fig.~\ref{fig:fig_2}(f)--(h)]. Furthermore, the largest eigenvalue collapses as a function of the parameter ratio $\alpha/\eta$ across $\eta$ values [Fig.~\ref{fig:fig_2}(e)], indicating 
that the parameter ratio is the single independent control parameter 
governing statistical distinguishability in this parameter space.

The above results motivate us to better understand the dependence of FIM on the transition orders. In Fig.~\ref{fig:fig_3} we compare the order parameter and its PDFs for the two Vicsek models of different transition order. For pseudo-continuous transitions, the PDFs remain unimodal, while the discontinuous transition exhibits bimodal PDFs whose relative weights shift across the transition and become comparable near criticality [Fig.~\ref{fig:fig_3}(c)(d)]. The weight redistribution indicates that near a discontinuous transition, the steady-state distribution can be approximated as a mixture of coexisting ordered and disordered phases, $p_N(\bm{x}|\mu)
=w(\mu)p_o(\bm{x}|\mu)
+[1-w(\mu)]p_d(\bm{x}|\mu)$,
where \(w\) is the probability weight of the ordered phase. For macroscopically
distinguishable phases, the FIM can be decomposed into contributions
from fluctuations within each phase and from changes in their relative
weights. The latter, $G_{\mathrm{mix}} =\frac{(\partial_\mu w)^2}{w(1-w)}$,  dominates in the thermodynamic limit. By large-deviation theory, its asymptotic behavior is 
\begin{equation}
G_{\mathrm{mix}}
\simeq N^2[\varphi'(\mu)]^2w(1-w),
\end{equation}
where $\varphi(\mu)$ is the rate-function difference between the
two phases. Hence the FIM peak at phase coexistence scales as $G_{\max} \sim N^2$, peaking at equal phase weights ($w=1/2$); see SM Sec.~\ref{Fisher information of a phase coexistence mixture} for the full derivation.

To test these predictions, we consider the complete-graph $q$-state Potts model, an analytically tractable benchmark whose PDFs of order parameter exhibit features similar to those observed in the two Vicsek models [Fig.~\ref{fig:fig_3}(g)(h)]. We calculate the
FIM of the inverse temperature based on the FDT $G_{\beta\beta}=\mathrm{Var}(H)$, by numerical enumeration over macrostates. As shown in
Fig.~\ref{fig:fig_4}, the FIM peak value scales as
$G_{\max}\sim N$ for continuous transition ($q=2$),
whereas it scales as $G_{\max}\sim N^2$ (matching the analytical prefactor in Fig.~\ref{fig:fig_4}(d)) for discontinuous transition ($q=3$). The latter is consistent with the
phase-coexistence mechanism derived above. Analytical derivation of the finite size scaling and the scaling behavior near criticality $\beta_c$ for $q=2$ is given in SM Sec.~\ref{potts_model_analytic}. These results illustrate
how the system-size dependence of the FIM peak can distinguish the
two transition orders in this analytically tractable model. 

In summary, our results establish the Fisher information matrix as 
a model-free geometric probe of nonequilibrium criticality that 
requires neither a Hamiltonian nor an explicit partition function. 
Across both pseudo-continuous and discontinuous flocking transitions, the 
FIM locates critical manifolds, and its eigenstructure separates
stiff directions, which are orthogonal to the critical manifold, from sloppy
ones aligned with physically meaningful parameter combinations. Furthermore, we show how FIM can characterize discontinuous transitions: the FIM peak scales as $N^2$, as verified analytically and numerically in the Potts model. The scaling originates from the mixture of coexisting phases, with direct relevance to phase-separating or band-forming nonequilibrium systems.

At the same time, the nonparametric estimator is limited to 
low-dimensional distributions, which likely accounts for the 
absence of clean finite-size scaling in the Vicsek model. 
Computationally, we have explored parameter spaces up to three 
dimensions, but it is promising to extend the data-driven framework to higher-dimensional spaces and broader 
classes of nonequilibrium systems -- from driven transport to
biological collectives.

\bibliographystyle{unsrt}
\bibliography{mybib}

\end{document}

\title{Supplemental Material for\\
``Fisher Information Geometry and Scaling of Flocking Transitions''}
\author{Yuewei Du$^{1}$}
\author{Bing Yang$^{2}$}
\author{Fanlong Meng$^{3,4}$}
\author{Weikang Wang$^{3,4}$}
\affiliation{$^{1}$Department of Physics, Imperial College London, London, United Kingdom}
\affiliation{$^{2}$Zhejiang Key Laboratory of Micro-Nano Quantum Chips and Quantum Control, School of Physics, Zhejiang University, China}
\affiliation{$^{3}$Institute of Theoretical Physics, Chinese Academy of Sciences, Beijing, China}
\affiliation{$^{4}$School of Physical Sciences, University of Chinese Academy of Sciences, Beijing, China}

\maketitle

\renewcommand{\thesection}{S\arabic{section}}
\renewcommand{\thesubsection}{S\arabic{section}.\arabic{subsection}}
\renewcommand{\theequation}{S\arabic{equation}}
\renewcommand{\thefigure}{S\arabic{figure}}
\renewcommand{\thetable}{S\arabic{table}}
\makeatletter
\def\p@subsection{}
\makeatother

\section{Simulation details}
We first simulate the dynamics for a long equilibration period before collecting data. After equilibration, we randomly choose $N_{\rm ran}=20$ number of particle orientations $\theta_i$ from the steady-state configurations. Since the collective heading $\bar\theta$ varies arbitrarily across independent realizations, we use the centered orientation $\delta\theta_i = \mathcal{W}(\theta_i - \bar\theta)$ as the observable, where $\bar\theta = \mathrm{arg}\!\left(\frac{1}{N}\sum_{j=1}^{N} e^{i\theta_j}\right)$ is the circular mean heading over the configuration and $\mathcal{W}(\cdot)$ denotes the wrapping operation onto $(-\pi, \pi]$. With $N_{\rm real} = 10,000$ independent realizations, this yields $N_{\rm ran} \times N_{\rm real}$ samples per parameter value $\mu_i$, from which we construct the PDF $P(\theta - \bar\theta \mid \mu_i)$. The dynamic equations for the two Vicsek models are defined in the following sections.

\subsection{Model I}
Model~I corresponds to the standard Vicsek model with pure alignment interactions and scalar angular noise~\cite{vicsek1995novel,gregoire2004onset}. We consider $N$ self-propelled point particles moving at a constant speed $v_0$ in a two-dimensional box of linear size $L$ with periodic boundary conditions, giving a mean particle density $\rho = N/L^2$. At each discrete time step $\Delta t = 1$, the heading angle $\theta_j$ and position $\mathbf{x}_j$ of particle $j$ are updated synchronously according to
\begin{align}
    \theta_j^{t+1} &= \arg\!\left[\sum_{k \sim j} e^{i\theta_k^t}\right] + \eta\,\xi_j^t, \label{sm:eq:vicsek_angle}\\
    \mathbf{x}_j^{t+1} &= \mathbf{x}_j^t + v_0 \mathbf{e}(\theta_j^{t})\Delta t, \label{sm:eq:vicsek_pos}
\end{align}
where $k \sim j$ denotes all particles within the interaction radius $R$ of particle $j$, $\eta$ is the scalar noise strength, $\xi_j^t \in [-1/2, 1/2]$ is the delta-correlated white noise, and $\mathbf{e}(\theta) = (\cos\theta, \sin\theta)$ is the unit heading vector. We simulate the model within the parameter space and system sizes in which the system exhibits a pseudo-continuous transition:  particle speed $v_0 = 0.03$, interaction radius $R = 1$, density $\rho = 4.0$, and noise strength $\eta=2.0$ (unless otherwise specified). Specifically, for the two-dimensional parameter slices presented in the main text, we fix $\eta = 3.3$ in Fig.~1(b), 1(c), and~1(e), and $\rho = 2.76$ in Fig.~1(d).

\subsection{Model II}
In addition to the standard alignment interaction, the model includes a short-range two-body interaction that introduces cohesion, while the noise enters as a vectorial rather than scalar one. The heading of particle $j$ is updated according to
\begin{equation}
    \theta_j^{t+1} = \arg\!\left[\alpha\sum_{k\sim j}e^{i\theta_k^t} + \kappa\sum_{k\sim j}f_{jk}^t\,e^{i\theta_{jk}^t} + \eta\,n_c\,e^{i\xi_j^t}\right],
    \label{sm:eq:chate}
\end{equation}
where $\eta$ controls the vectorial noise amplitude with $\xi_j^t$ uniformly distributed on $[-\pi, \pi]$. $\alpha$ and $\kappa$ control the alignment and cohesive interactions, respectively, $\theta_{jk}^t$ denotes the direction from particle $j$ to particle $k$, $n_c$ is the number of nearest neighbors of particle $j$. The pairwise force $f_{jk}$ combines a hard-core repulsion, a linear attractive regime, and a constant attractive regime,
\begin{equation}
    f_{jk} = \begin{cases}
        -\infty & r_{jk} < r_c,\\
        \dfrac{1}{4}\,\dfrac{r_{jk}-r_e}{r_a - r_e} & r_c < r_{jk} < r_a,\\
        1 & r_a < r_{jk} < r_0,
    \end{cases}
\label{eq:f_jk}
\end{equation}
with $r_c=0.2$, $r_e=0.5$, $r_a=0.8$, and $r_0=1.0$. The position of each particle is updated as in Model I (Eq.~\eqref{sm:eq:vicsek_pos}). The simulation parameters are typical parameters in \cite{gregoire2004onset, crosato2018thermodynamics}: particle speed $v_0 = 0.05$, number of neighbors $n_c=20$, alignment strength $\alpha = 3$, cohesion weight $\kappa = 20$, density $\rho = 1/16$, and noise strength $\eta=1.0$ (unless otherwise specified).

\section{Fisher information estimation details}
We estimate the Fisher information matrix (FIM) nonparametrically from configuration samples \cite{har2016nonparametric}. We choose the centered heading angle $\boldsymbol{x} = \theta - \bar{\theta}$ as the variable and control/thermodynamic parameters $\boldsymbol{\mu}$ (e.g., $R$, $\rho$ and $\eta$) as the parameter vector. We first reconstruct the probability density function $p(\boldsymbol{x}|\boldsymbol{\mu})$ nonparametrically using the Density Estimation using Field Theory (DEFT) method~\cite{kinney2014estimation, bialek1996field}, implemented via its public Python package~\cite{deft}. Second, using the estimated densities $p(\boldsymbol{x}|\boldsymbol{\mu})$ across neighboring parameter points, we evaluate the FIM elements via centered finite differences:
\begin{equation}
\begin{aligned}
    G_{ij}(\boldsymbol{\mu}) \approx \int &\frac{p(x|\boldsymbol{\mu}+\Delta\mu_i \hat{\mathbf{e}}_i) - p(x|\boldsymbol{\mu}-\Delta\mu_i \hat{\mathbf{e}}_i)}{2\Delta\mu_i} \\
    &\times \frac{p(x|\boldsymbol{\mu}+\Delta\mu_j \hat{\mathbf{e}}_j) - p(x|\boldsymbol{\mu}-\Delta\mu_j \hat{\mathbf{e}}_j)}{2\Delta\mu_j} \frac{\mathrm{d}x}{p(x|\boldsymbol{\mu})},
\end{aligned}
\label{sm:eq:fim_fd}
\end{equation}
where $\hat{\mathbf{e}}_i$ is the unit vector along the $i$-th parameter axis and $\Delta\mu_i$ is the corresponding finite-difference step size. Centered differences are used throughout to ensure numerical stability.

\begin{figure*}[!htbp]
    \includegraphics[width=0.66\linewidth]{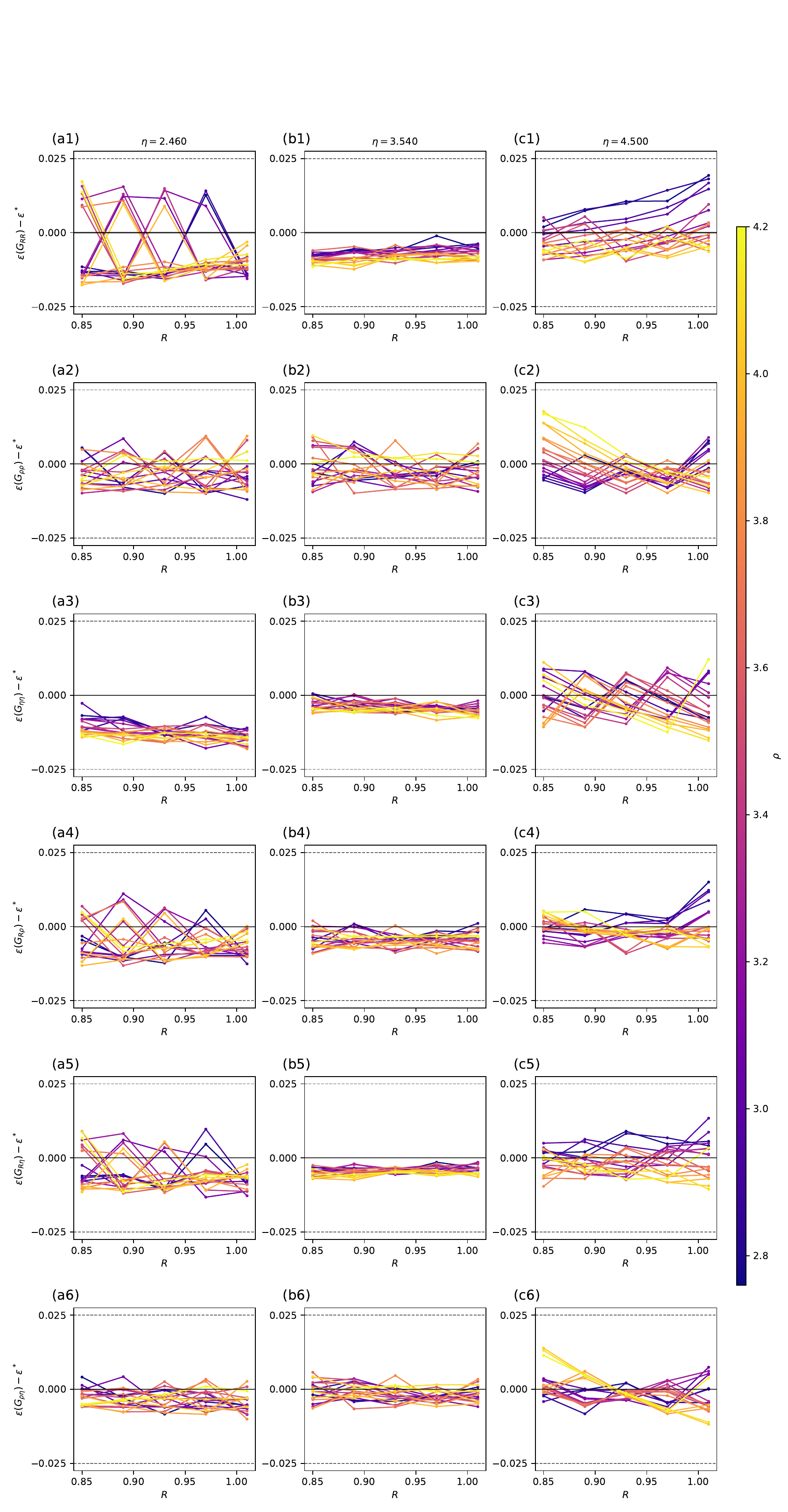}
    \caption{Accuracy of the Fisher information matrix (FIM) estimate in Model~I. Each panel plots $\epsilon(G_{ij}) - \epsilon^{*}$ versus $R$. Columns~(a), (b), and (c) correspond to three fixed noise strengths $\eta$ indicated above each column, and rows~1--6 show, from top to bottom, the six independent FIM components: (1)~$G_{RR}$, (2)~$G_{\rho\rho}$, (3)~$G_{\eta\eta}$, (4)~$G_{R\rho}$, (5)~$G_{R\eta}$, and (6)~$G_{\rho\eta}$. Thus for example, panel~(b4) shows $\epsilon(G_{R\rho}) - \epsilon^{*}$ versus $R$ at the noise strength of column~(b), with colored curves denoting different densities $\rho$. Solid and dashed horizontal lines indicate zero deviation and the $\pm 0.025$ tolerance band around $\epsilon^{*}$: points within the band meet the accuracy criterion and are retained, whereas points outside indicate step-size selection failure and are excluded from the analysis.}
\label{fig:model_1_epsilon}
\end{figure*}

\begin{figure*}[!htbp]
    \includegraphics[width=\linewidth]{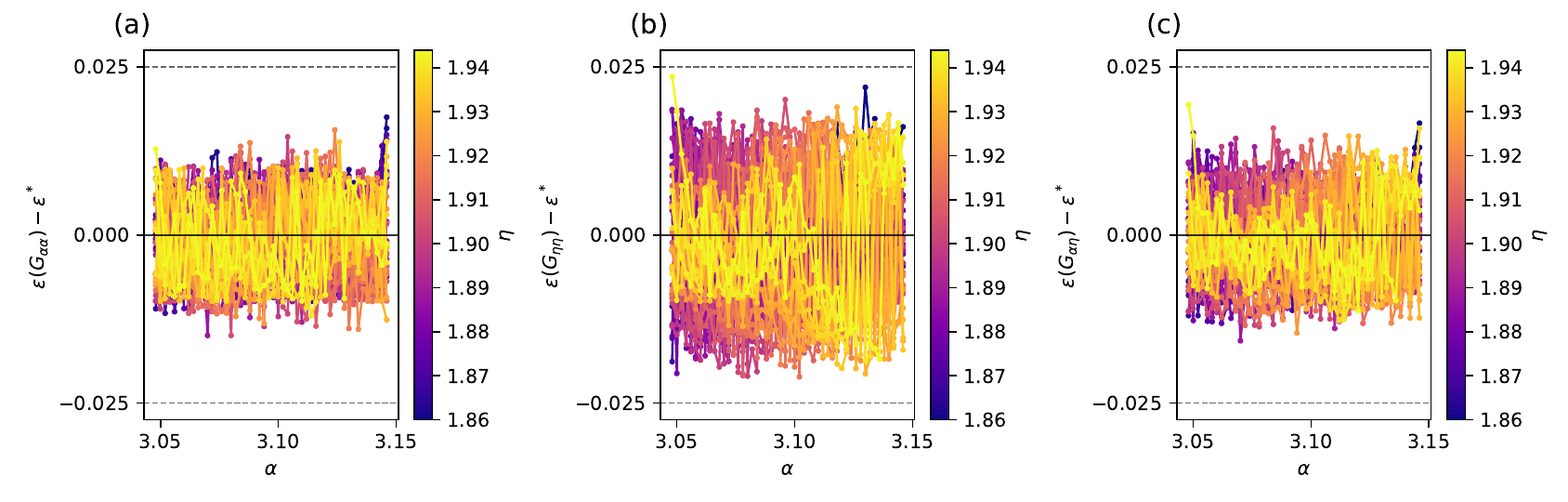}
    \caption{Accuracy of the Fisher-information estimate in Model II. (a)--(c) $\epsilon(G_{\alpha\alpha})-\epsilon^{*}$, $\epsilon(G_{\eta\eta})-\epsilon^{*}$, and $\epsilon(G_{\alpha\eta})-\epsilon^{*}$ as functions of $\alpha$, across noise strengths $\eta$ (colored curves), with $\epsilon$ and $\epsilon^{*}$ defined as in Fig.~\ref{fig:model_1_epsilon}. Solid and dashed horizontal lines mark zero deviation and the $\pm 0.025$ tolerance band.}
\label{fig:model_2_epsilon}
\end{figure*}

The numerical accuracy of Eq.~\eqref{sm:eq:fim_fd} depends critically on the choice of step size $\Delta\mu_i$. Following Ref.~\cite{har2016nonparametric}, we quantify the relative estimation error using the dimensionless parameter
\begin{equation}
    \epsilon_{ij}^2 = \frac{2}{N_{\mathrm{esti}}\,\left| G_{ij}(\boldsymbol{\mu})\right| \,\Delta\mu_i \Delta\mu_j},
    \label{sm:eq:epsilon_criterion}
\end{equation}
where $N_{\mathrm{esti}}$ is the number of samples used in the estimation. As established in Ref.~\cite{har2016nonparametric}, $\epsilon \sim 0.05$ yields well-controlled statistical and discretization errors; accordingly, we set a target value $\epsilon^* = 0.05$ with a tolerance band of $\pm 0.025$. For each parameter direction $\mu_i$ (evaluating diagonal elements $G_{ii}$), the optimal step size $\Delta\mu_i$ is selected via a bisection search: starting from the smallest available grid spacing, $\Delta\mu_i$ is iteratively adjusted: increased if $\epsilon_{ii} > \epsilon^*$ and decreased otherwise--until $\epsilon_{ii}$ falls within $[0.025, 0.075]$. For off-diagonal elements, we evaluate $G_{ij}$ directly using the optimal step sizes $\Delta\mu_i$ and $\Delta\mu_j$ when estimating $G_{ii}$ and $G_{jj}$, and substitute the resulting $G_{ij}$ back into Eq.~\eqref{sm:eq:epsilon_criterion} to compute $\epsilon_{ij}$. We find that $\epsilon_{ij}$ naturally falls within the tolerance band, confirming the numerical accuracy of the off-diagonal estimates. Fig.~\ref{fig:model_1_epsilon} and~\ref{fig:model_2_epsilon} summarize the resulting estimation accuracy across the scanned parameter ranges for Model~I and Model~II, respectively. Throughout the paper, FIM values are smoothed using a sliding window of width $2w_0+1$ along each parameter axis: in one dimension, the value at grid index $i$ is averaged over $\{i-w_0, \dots, i+w_0\}$ (corresponding to parameter points around $\mu_i$), extending naturally to a $(2w_0+1)^D$ neighborhood in a $D$-dimensional parameter space. Key algorithmic parameters are summarized as follows: number of samples used for DEFT $N_{\mathrm{esti}}=200,000$, number of grid bins for DEFT $G=100$, smoothness parameter for DEFT $\alpha_{\mathrm{deft}}=1$ and sliding window size $w_0=2$.

\section{Complementary FIM results for Models~I and~II}
\label{sm:sec:complementary_fim}

\begin{figure*}[!htbp]
    \includegraphics[width=\linewidth]{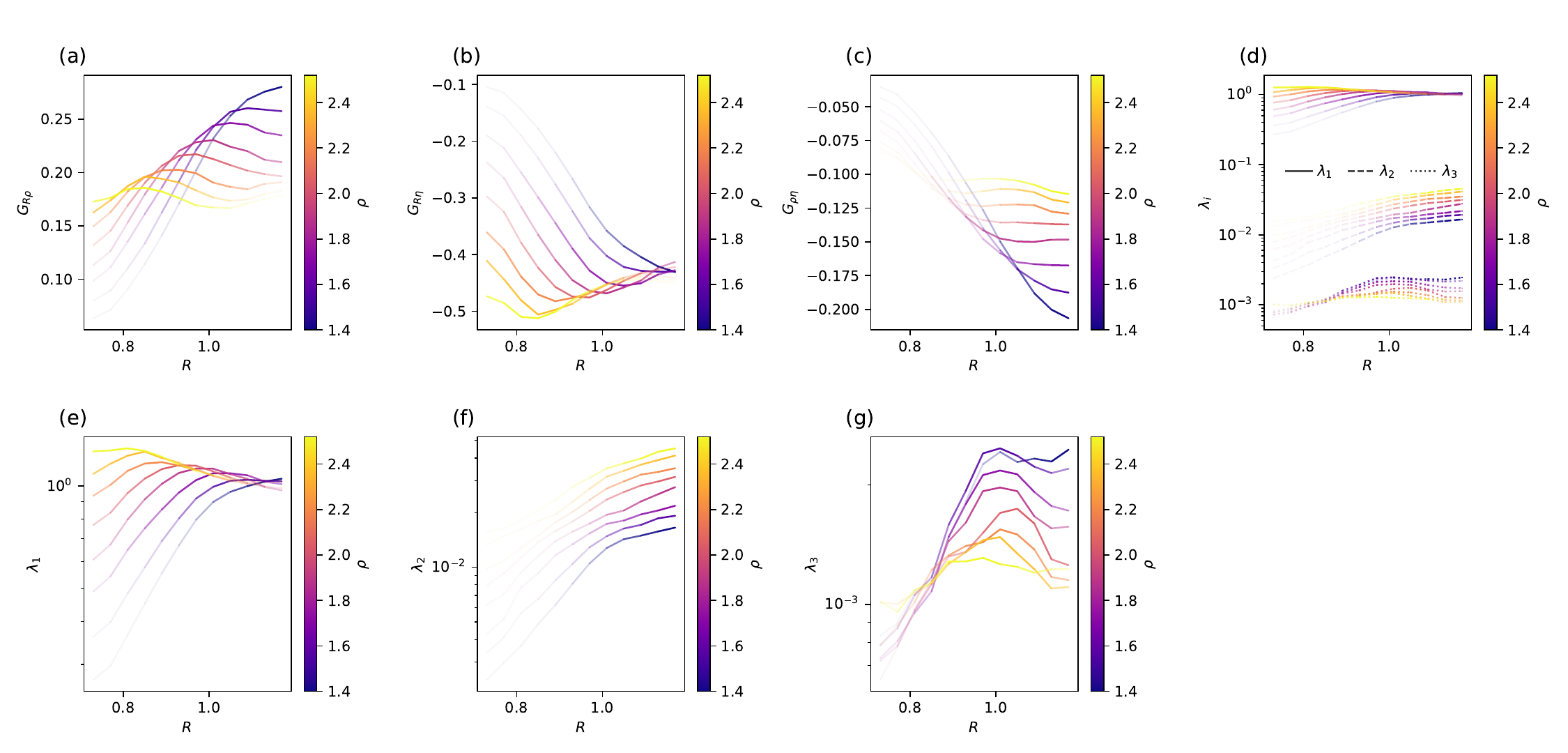}
\caption{Complementary FIM analysis of Model I.
(a)--(c) Off-diagonal components $G_{R\rho}$, $G_{R\eta}$, and 
$G_{\rho\eta}$ as functions of $R$: $G_{R\rho}$ is positive, while 
$G_{R\eta}$ and $G_{\rho\eta}$ are negative throughout; $G_{R\rho}$ and $G_{R\eta}$ 
exhibit peaks near $R_c$, whereas $G_{\rho\eta}$ exhibits a kink.
(d) Full eigenvalue spectrum of the FIM: eigenvalues span three orders 
of magnitude, a signature of sloppiness.
(e)--(g) Individual eigenvalues $\lambda_i$ (zoom-in of~(d)).}
\label{fig:model_1_sm}
\end{figure*}

\begin{figure*}[!htbp]
    \includegraphics[width=\linewidth]{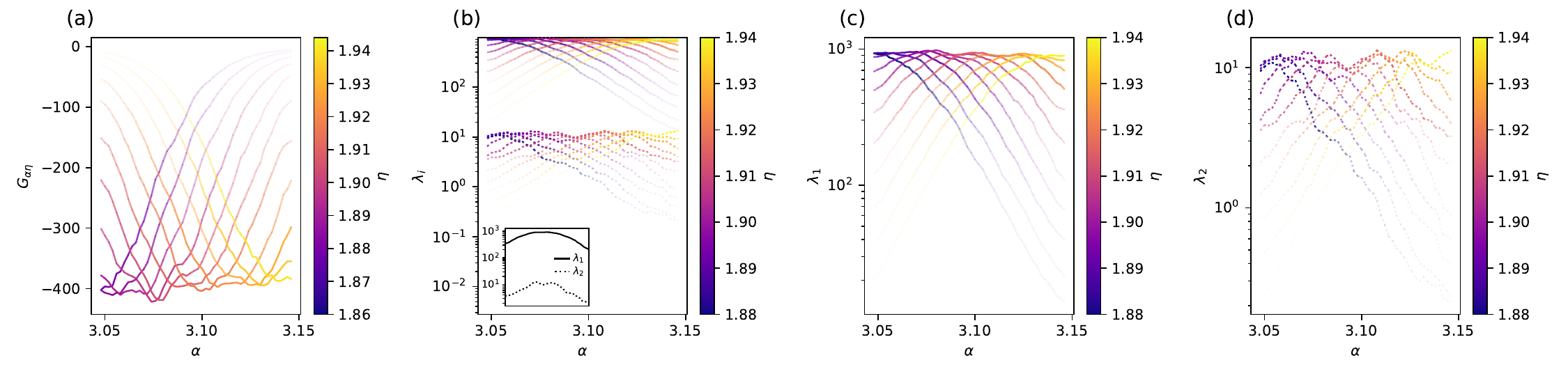}
\caption{Complementary FIM analysis of Model II.
(a) Off-diagonal component $G_{\alpha\eta}$ as a function of $\alpha$.
(b) Eigenvalue spectrum: $\lambda_1$ (solid) and $\lambda_2$ (dashed) 
are separated by roughly two orders of magnitude near criticality, 
a signature of sloppiness. Inset: single-$\eta$ slice.
(c)(d) Individual eigenvalues $\lambda_i$ (zoom-in of~(b)).}
\label{fig:model_2_sm}
\end{figure*}

\begin{figure}[!htbp]
    \includegraphics[width=\linewidth]{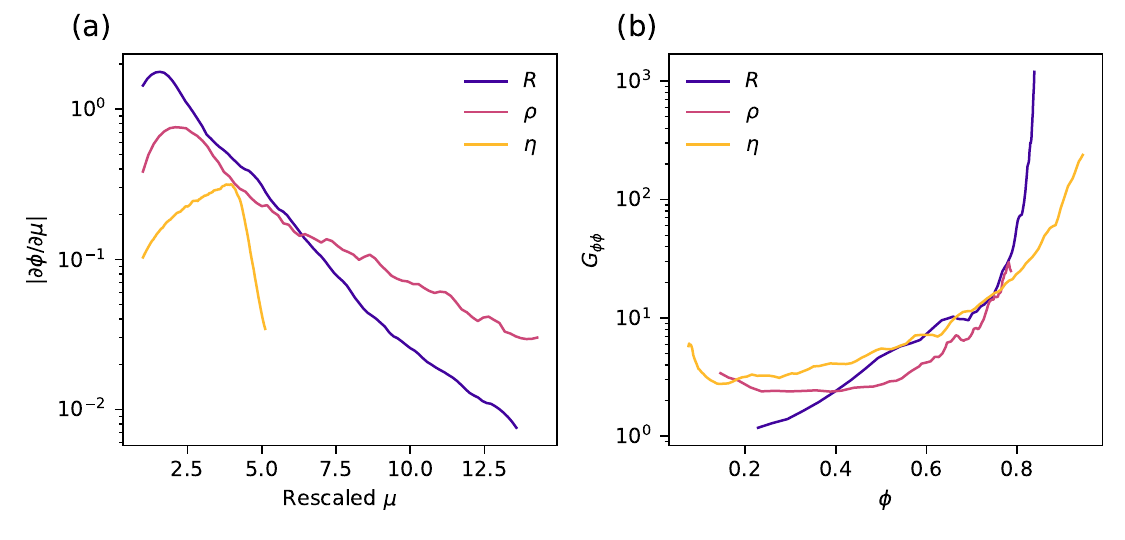}
    \caption{Fisher information of the order parameter $G_{\phi\phi}$ for $\mu \in \{R, \rho, \eta\}$. (a)~Sensitivity $|\partial\phi/\partial\mu|$ versus rescaled parameter $\tilde{\mu} = \mu/\mu_{\min}$ (sharing a common starting point for direct magnitude comparison), peaking near each respective critical point. (b)~$G_{\phi\phi}$ versus order parameter $\phi$, increasing monotonically across all three parameters so that the singular structures in $G_{\mu\mu}$ are driven by $|\partial\phi/\partial\mu|$ (yielding peaks for $R$ and $\rho$, and a kink for $\eta$).}
    \label{fig:fim_of_phi}
\end{figure}

To complement the main-text analysis, Figs.~\ref{fig:model_1_sm} and~\ref{fig:model_2_sm} present the full off-diagonal Fisher information matrix (FIM) components and eigenvalue spectra for Models~I and~II, respectively.

For Model~I (Fig.~\ref{fig:model_1_sm}), the off-diagonal components exhibit distinct signatures across the pseudo-continuous transition: $G_{R\rho}$ stays positive and peaks near the critical point $R_c$, $G_{R\eta}$ remains negative with a pronounced negative peak near $R_c$, and $G_{\rho\eta}$ stays negative while displaying a kink across the transition [Figs.~\ref{fig:model_1_sm}(a)--\ref{fig:model_1_sm}(c)]. Diagonalizing the full $3\times 3$ FIM matrix reveals that the eigenvalues $\lambda_i$ span roughly three orders of magnitude [Figs.~\ref{fig:model_1_sm}(d)--\ref{fig:model_1_sm}(g)], demonstrating pronounced parameter sloppiness.

For Model~II (Fig.~\ref{fig:model_2_sm}), the off-diagonal component $G_{\alpha\eta}$ varies smoothly as a function of $\alpha$ across different noise levels $\eta$ [Fig.~\ref{fig:model_2_sm}(a)]. Near the discontinuous transition, the two eigenvalues $\lambda_1$ and $\lambda_2$ separate by approximately two orders of magnitude [Figs.~\ref{fig:model_2_sm}(b)--\ref{fig:model_2_sm}(d)].

To uncover the origin of the singular features observed in the parameter-space Fisher information $G_{\mu\mu}$ for control parameters $\mu \in \{R, \rho, \eta\}$, we project the diagonal Fisher information onto the order parameter $\phi$ via the coordinate transformation
\begin{equation}
    G_{\phi\phi} = \frac{G_{\mu\mu}}{(\partial\phi/\partial\mu)^2},
    \label{sm:eq:fim_phi_transform}
\end{equation}
so that $G_{\mu\mu} = (\partial\phi/\partial\mu)^2 G_{\phi\phi}$. As shown in Fig.~\ref{fig:fim_of_phi}, $G_{\phi\phi}$ increases monotonically with $\phi$ across all three parameter scans, reflecting that more ordered state is more sensitive to perturbations. Because $G_{\phi\phi}$ itself is smooth and monotonic, the non-monotonic and singular behavior of $G_{\mu\mu}$ is governed primarily by the sensitivity $|\partial\phi/\partial\mu|$: where $|\partial\phi/\partial\mu|$ peaks near criticality for $R$ and $\rho$, $G_{RR}$ and $G_{\rho\rho}$ develop peaks, whereas the behavior of $|\partial\phi/\partial\mu|$ with respect to $\eta$ produces a kink in $G_{\eta\eta}$. Expressing the Fisher information in terms of the collective order parameter $\phi$ therefore isolates the sensitivity origin of the singular signatures in the parameter-space FIM.

\subsection{Data collapse and scaling distribution}
\begin{figure*}[!htbp]
    \includegraphics[width=\linewidth]{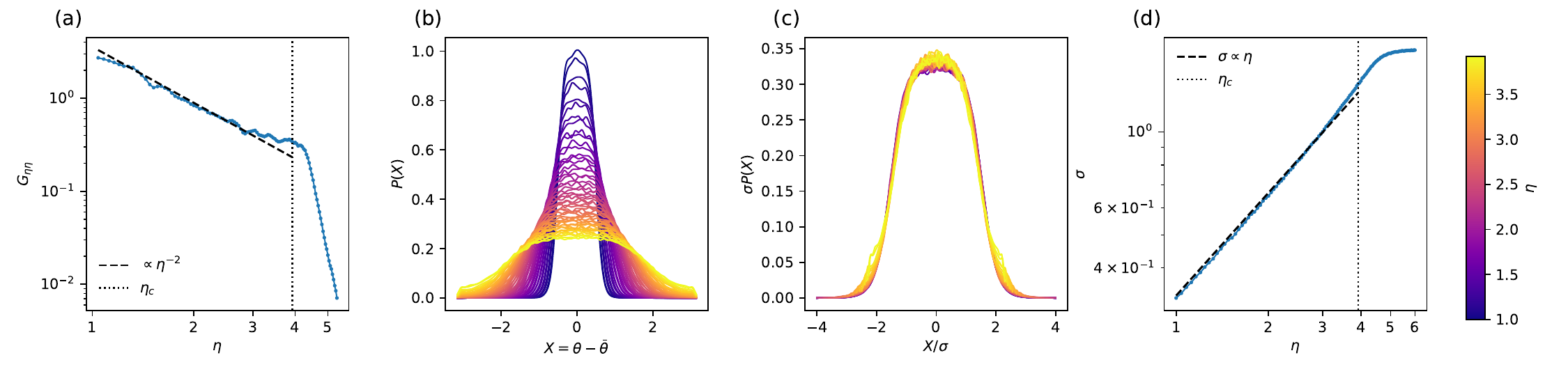}
\caption{Scaling distribution analysis for Model I.
(a) $G_{\eta\eta}$ versus $\eta$.
(b) Raw angular PDF $P(\theta - \bar\theta)$ versus 
$\theta - \bar\theta$ for several values of $\eta$.
(c) Rescaled PDF $\sigma P(\theta-\bar\theta)$ versus 
$(\theta-\bar\theta)/\sigma$: curves collapse onto a single scaling 
function in the ordered phase (same data as Fig.~1(f)).
(d) Standard deviation $\sigma$ versus $\eta$: $\sigma$ grows 
approximately linearly in the ordered phase.}
\label{fig:scaling_distribution}
\end{figure*}

We first show how the data collapse observed in Fig.~\ref{fig:scaling_distribution}(c) is equivalent to the raw angular 
distributions $P(\theta-\bar\theta|\eta)$ following a scaling form. Recall that for the scaling distribution,
\begin{equation}
P(\theta - \bar\theta\,|\,\eta) = \frac{1}{\sigma(\eta)}\,
f\!\left(\frac{\theta-\bar\theta}{\sigma(\eta)}\right),
\label{eq:scaling_form}
\end{equation}
where $f$ is a universal function and $\sigma(\eta)$ is the standard deviation. Therefore, plotting $\sigma P$ against $(\theta-\bar\theta)/\sigma$ collapses 
all curves onto the universal function $f$, as observed in 
Fig.~\ref{fig:scaling_distribution}(b,c). Substituting Eq.~\eqref{eq:scaling_form} into the FIM definition and changing variables to 
$u = (\theta-\bar\theta)/\sigma$,
\begin{align}
G_{\eta\eta} &= \int P\,(\partial_\eta \ln P)^2\,d\theta \notag\\
&= \left(\frac{\sigma'}{\sigma}\right)^2
\int f(u)\,(1+u\,f'(u)/f(u))^2\,du,
\end{align}
where $\sigma' = d\sigma/d\eta$. The integral is a finite, 
$\eta$-independent constant determined by the shape of $f$ alone. Indeed, we find that in this case $\sigma \propto \eta$ [Fig.~\ref{fig:scaling_distribution}(d)], which physically means $\eta$ is the only relevant scale 
governing angular fluctuations deep in the ordered phase. Since $\sigma'/\sigma = 1/\eta$, we obtain,
\begin{equation}
G_{\eta\eta} \propto \eta^{-2},
\end{equation} 
in agreement with Fig.~\ref{fig:scaling_distribution}(a).

\subsection{Finite size effect}

\begin{figure*}[!htbp]
    \includegraphics[width=\linewidth]{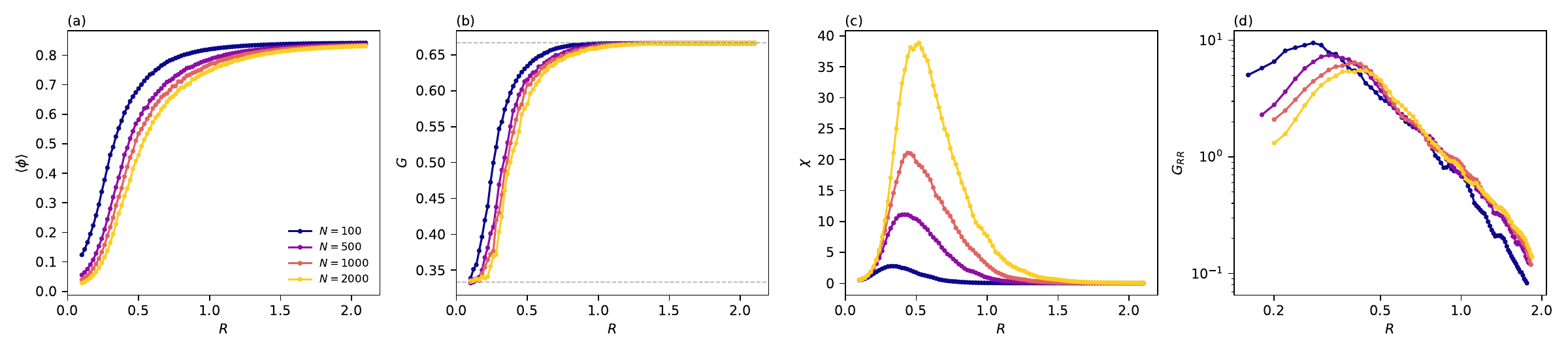}
\caption{Finite-size comparison of $G_{RR}$ against other transition measures in Model~I across system sizes $N$: (a)~order parameter $\langle\phi\rangle$, (b)~Binder cumulant $G$ (dashed lines at $2/3$ and $1/3$), (c)~susceptibility $\chi$, and (d)~Fisher information $G_{RR}$.}
    \label{fig:model_1_fse_of_R}
\end{figure*}

\begin{figure*}[!htbp]
    \includegraphics[width=\linewidth]{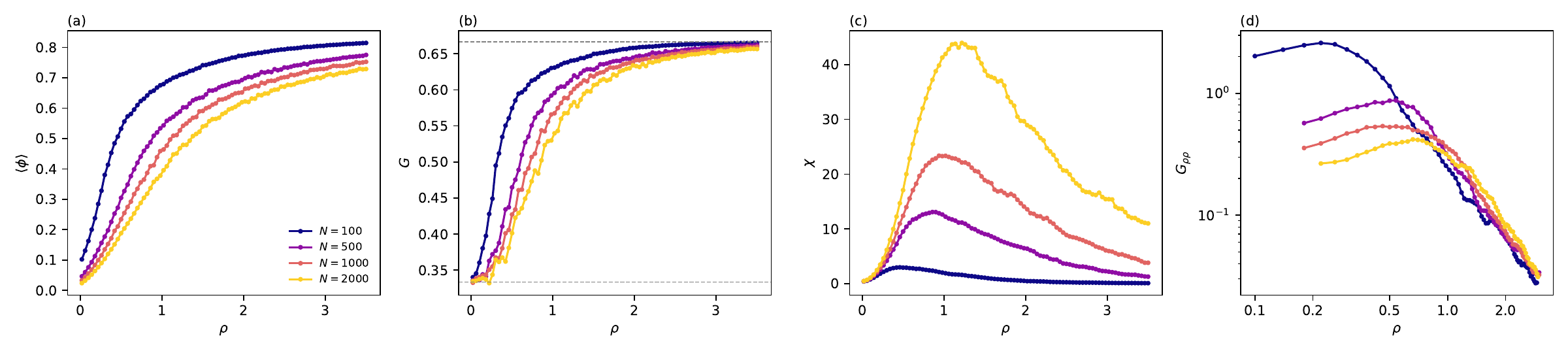}
    \caption{Finite-size comparison of $G_{\rho\rho}$ against other transition measures in Model~I across system sizes $N$, showing the same set of observables as in Fig.~\ref{fig:model_1_fse_of_R} with $G_{\rho\rho}$ in the FIM panel.}
    \label{fig:model_1_fse_of_rho}
\end{figure*}

\begin{figure*}[!htbp]
    \includegraphics[width=\linewidth]{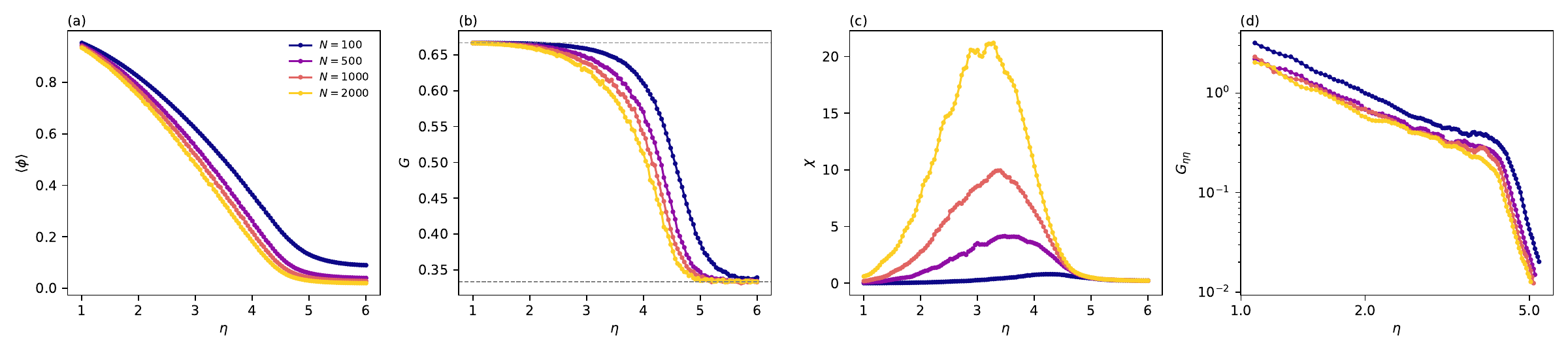}
    \caption{Finite-size comparison of $G_{\eta\eta}$ against other transition measures in Model~I across system sizes $N$, showing the same set of observables as in Fig.~\ref{fig:model_1_fse_of_R} with $G_{\eta\eta}$ in the FIM panel.}
    \label{fig:model_1_fse_of_eta}
\end{figure*}

\begin{figure*}[!htbp]
    \includegraphics[width=\linewidth]{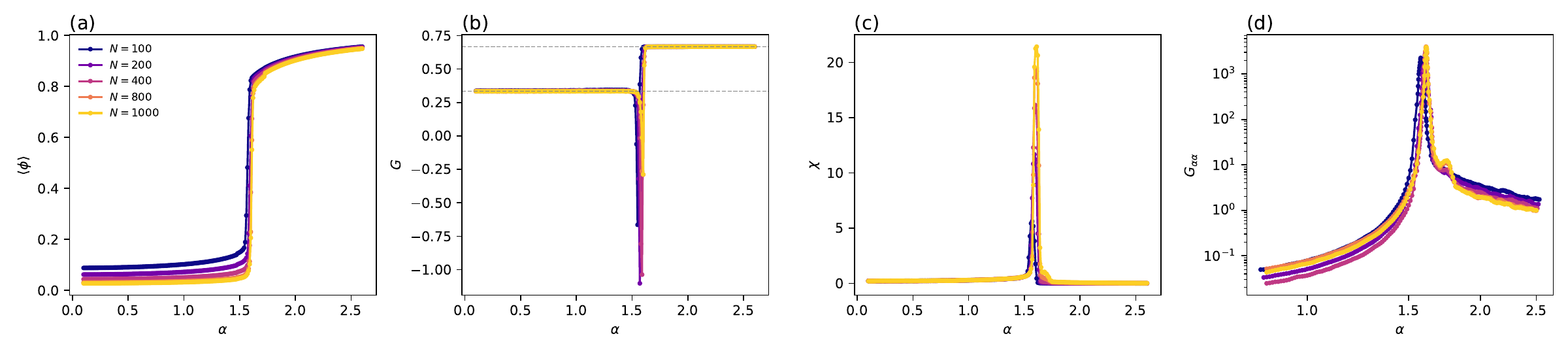}
    \caption{Finite-size comparison of $G_{\alpha\alpha}$ against other transition measures in Model~II across system sizes $N$, showing order parameter $\langle\phi\rangle$, Binder cumulant $G$ (with dashed lines at $2/3$ and $1/3$), susceptibility $\chi$, and Fisher information $G_{\alpha\alpha}$.}
    \label{fig:model_2_fse_of_alpha}
\end{figure*}

\begin{figure*}[!htbp]
    \includegraphics[width=\linewidth]{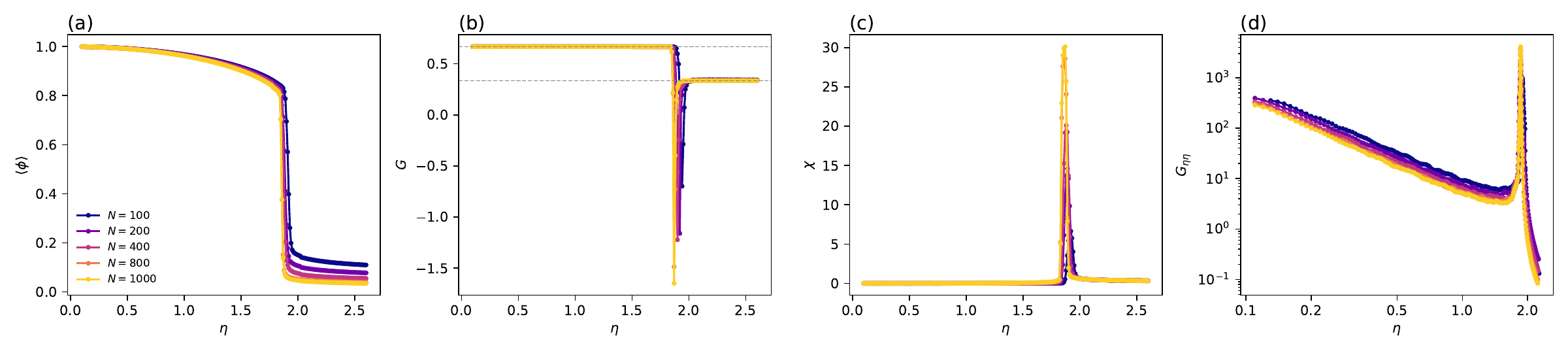}
    \caption{Finite-size comparison of $G_{\eta\eta}$ against other transition measures in Model~II across system sizes $N$, showing order parameter $\langle\phi\rangle$, Binder cumulant $G$ (with dashed lines at $2/3$ and $1/3$), susceptibility $\chi$, and Fisher information $G_{\eta\eta}$. Unlike $G_{\alpha \alpha}$, $G_{\eta \eta}$ displays a sharp peak superposed on a monotonically decaying background across $\eta$.}
    \label{fig:model_2_fse_of_eta}
\end{figure*}

To benchmark the finite-size behavior of the Fisher information against conventional transition diagnostics, we compute order parameter $\langle\phi\rangle$, Binder cumulant $G=1 - \frac{\langle \phi^4 \rangle}{3\langle \phi^2 \rangle^2}$, and susceptibility $\chi=N\left(\langle \phi^2 \rangle - \langle \phi \rangle^2\right)$  across system sizes $N$, where $\langle\cdots\rangle$ denotes the steady-state ensemble average. Dashed horizontal reference lines in the Binder cumulant panels mark its theoretical limiting values $2/3$ (ordered phase) and $1/3$ (disordered phase) \cite{chate2008collective}.

For Model~I (pseudo-continuous transition; Figs.~\ref{fig:model_1_fse_of_R}--\ref{fig:model_1_fse_of_eta}), the peak positions of $G_{RR}$ and $G_{\rho\rho}$ (kink positions of $G_{\eta \eta}$) coincide with the peak of $\chi$, and Binder cumulant varies continuously across the transition while matching the $2/3$ and $1/3$ reference lines in the ordered and disordered regimes. With increasing $N$, the peak of $\chi$ grows whereas the peaks of $G_{RR}$ and $G_{\rho\rho}$ decrease, accompanied by a finite-size shift in the peak/kink locations of the FIM and the $\chi$ peak. Moreover, the FIM does not exhibit clean standard finite-size scaling, which is probably because it is evaluated from a marginal distribution rather than the full $N$-particle configuration distribution, part of the configurational information is lost.

For Model~II (discontinuous transition; Figs.~\ref{fig:model_2_fse_of_eta} and~\ref{fig:model_2_fse_of_alpha}), Binder cumulant exhibits a characteristic negative dip near the transition while approaching its theoretical values in the ordered and disordered limits. Both $\chi$ and the FIM increase with $N$ and pinpoint consistent transition locations, yet no clean finite-size scaling is observed. Unlike $G_{\alpha \alpha}$, $G_{\eta \eta}$ displays a sharp peak superposed on a monotonically decaying background across $\eta$, consistent with the behavior observed for $G_{\eta \eta}$ for Model~I.

\subsection{Power-law analysis}
\label{power_law_analysis}

\begin{figure}[!htbp]
    \includegraphics[width=\linewidth]{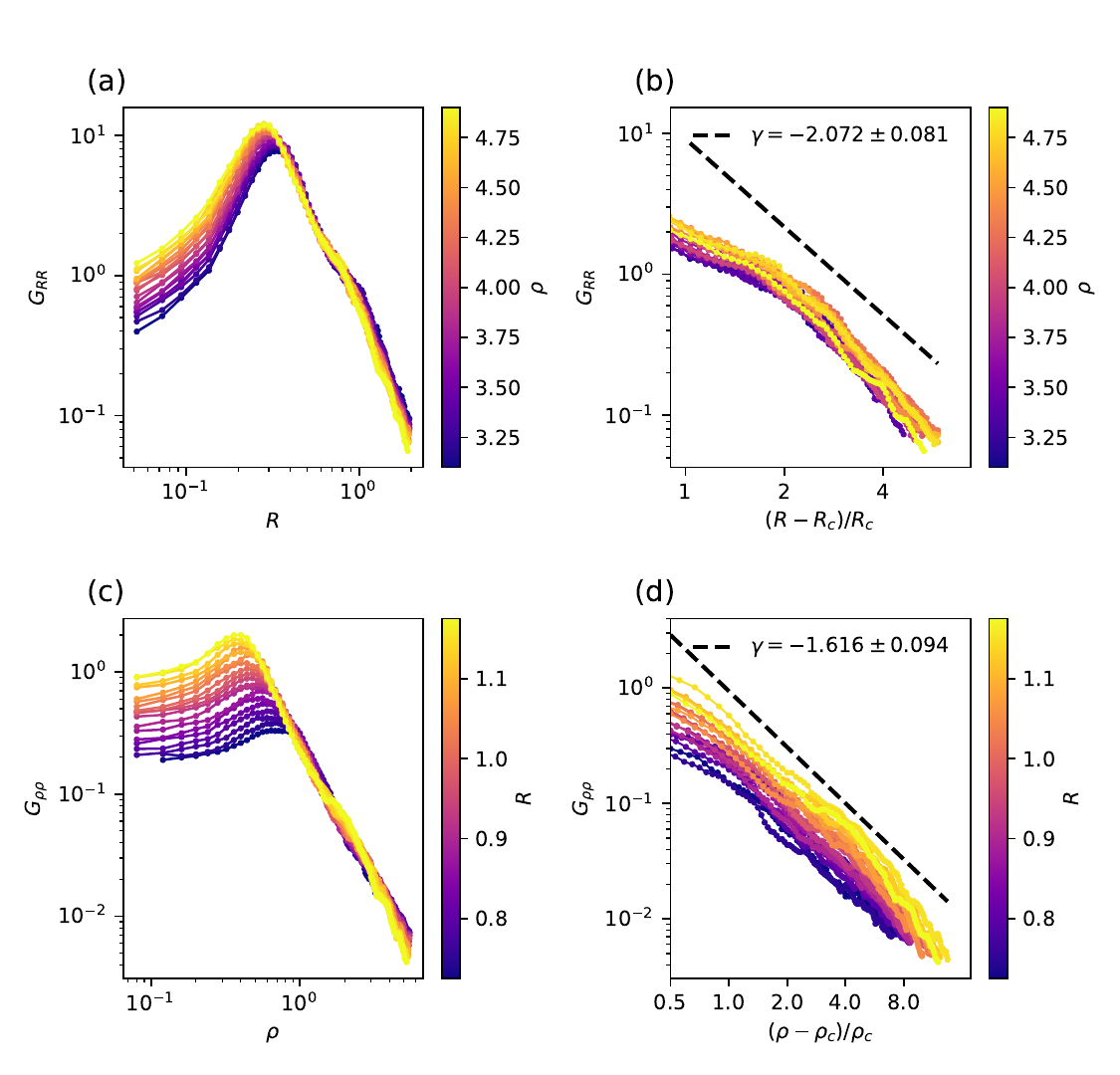}
    \caption{Power-law scaling of the Fisher information in Model~I. (a)~$G_{RR}$ versus $R$ at fixed $\rho$ (colored curves), and (b)~the same data replotted against the reduced distance $(R - R_c)/R_c$, where $R_c$ denotes the peak position of each curve. (c)~$G_{\rho\rho}$ versus $\rho$ at fixed $R$ (colored curves), and (d)~the same data replotted against $(\rho - \rho_c)/\rho_c$. Dashed lines indicate power-law fits extracting the empirical critical exponents.}
    \label{fig:power_law}
\end{figure}

We examine whether the diagonal Fisher information components $G_{RR}$ and $G_{\rho \rho}$ exhibit power-law scaling near the pseudo-continuous transition of Model~I (Fig.~\ref{fig:power_law}). For each scan curve, we identify the effective critical point $R_c$ (or $\rho_c$) from the peak position of $G_{RR}$ (or $G_{\rho\rho}$) and replot the data as functions of the dimensionless reduced distance to criticality. Clear power-law regimes emerge near criticality [Figs.~\ref{fig:power_law}(b) and~\ref{fig:power_law}(d)], from which we extract the empirical scaling exponents via power-law fits (dashed lines).

\section{Fisher information of a phase coexistence mixture}\label{Fisher information of a phase coexistence mixture}

To understand the enhanced Fisher information near a discontinuous
transition, we consider a system of $N$ interacting degrees of freedom, whose
microscopic configuration is denoted by
$\bm{x}=(\bm{x}_1,\ldots,\bm{x}_N)$. We denote by
$p_N(\bm{x}|\mu)$ the steady-state joint probability
distribution over the full configuration space, where $\mu$
is a scalar control parameter driving the system through a
discontinuous phase transition. Near the transition, the
steady-state distribution can be expressed as a mixture of
contributions from the coexisting ordered and disordered phases:
\begin{equation}
p_N(\bm{x}|\mu)=w(\mu)p_o(\bm{x}|\mu)
+[1-w(\mu)]p_d(\bm{x}|\mu),
\end{equation}
where $p_o$ and $p_d$ are the conditional distributions of the
microscopic configurations within the ordered and disordered
phases, respectively, and $w$ is the probability weight of the
ordered phase. Since the ordered and disordered phases are macroscopically distinguishable, their configuration-space supports have negligible overlap in the thermodynamic limit, i.e. $p_o(\bm{x}|\mu)\,p_d(\bm{x}|\mu)\approx 0$ pointwise, so the Fisher information of $\mu$ can be decomposed into contributions from fluctuations within each phase and from changes in their relative weights:
\begin{equation}
G_{\mu \mu}= wG_o+(1-w)G_d+ G_{\mathrm{mix}}.
\label{eq:fi_mixture_SM}
\end{equation}
Here, $G_o$ and $G_d$ are the Fisher information within the ordered
and disordered phases, respectively, defined as
\begin{equation}
G_{s} =
\int d\bm{x}\,
p_s(\bm{x}|\mu)
\left[
\partial_\mu\log p_s(\bm{x}|\mu)
\right]^2,
\qquad s=o,d.
\end{equation}
Within each phase, the correlation length remains finite and the system satisfies extensivity, so $G_o, G_d \sim O(N)$. The last term in Eq.~\ref{eq:fi_mixture_SM} quantifies the
information gained from the redistribution of probability between
the two phases, $G_{\mathrm{mix}}=\frac{(\partial_\mu w)^2}{w(1-w)}$, and dominates the contribution. Near phase coexistence, large-deviation theory gives the relative phase weights in the form,
\begin{equation}
\log\frac{w}{1-w}=N\varphi(\mu)+a(\mu),
\label{eq:weight_LDT_SM}
\end{equation}
where $\varphi$ is the rate function difference of the two phases, while $a$ accounts for the subleading
contributions. Here $\varphi(\mu_c)=0$ and $\varphi'(\mu_c)\neq 0$ define a discontinuous transition point. Differentiating Eq.~\eqref{eq:weight_LDT_SM} yields
\begin{equation}
\partial_\mu w
=
w(1-w)
\left[N\varphi'(\mu)+a'(\mu)\right].
\end{equation}
Provided the subleading term remains finite, the leading contribution associated with phase coexistence scales as
\begin{equation}
G_{\mathrm{mix}}
\simeq
N^2[\varphi'(\mu)]^2w(1-w).
\label{eq:fi_N2_SM}
\end{equation}

This result reveals the physical origin of the peaked Fisher information at a discontinuous transition. Near the transition point, the system switches sharply between two macroscopically distinct phases as the control parameter is varied. The resulting sharp redistribution of their statistical weights produces an $O(N^2)$ contribution to
the Fisher information. Since $w(1-w)$ is maximal when the
two phases have comparable weights $w=1/2$, the Fisher information peaks near equal-weight coexistence. 

\section{Complete-graph Potts model: an example of continuous and discontinuous transitions}
\label{potts_model_analytic}
\begin{figure}[!htbp]
    \includegraphics[width=\linewidth]{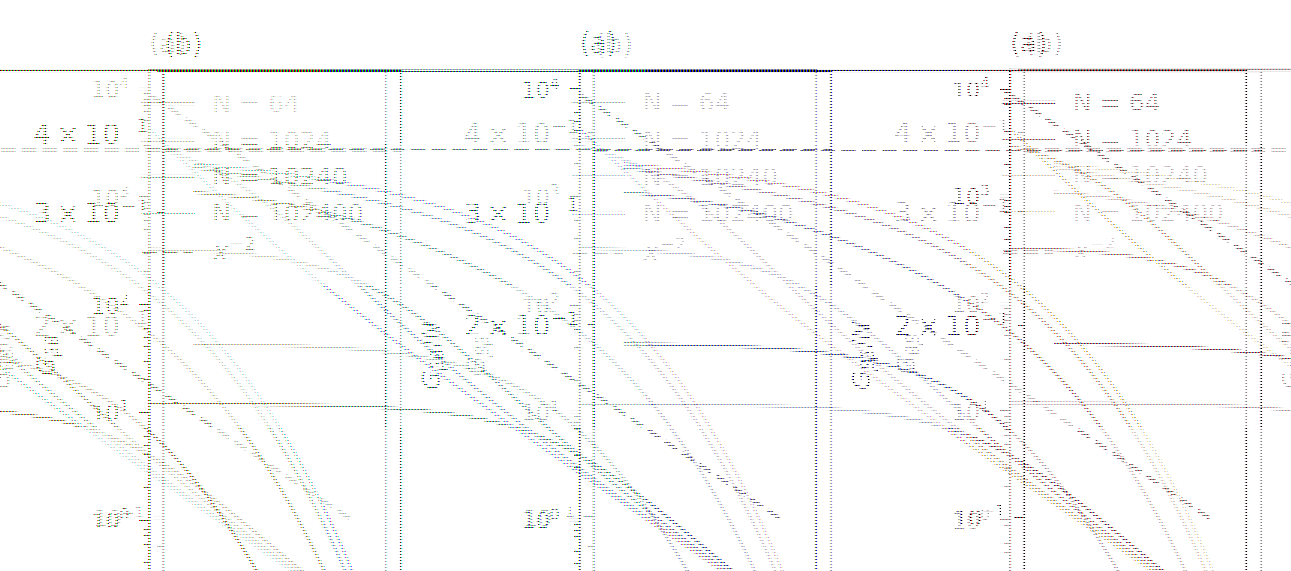}
    \caption{Finite-size scaling of the Fisher information $G_{\beta\beta}$ with respect to inverse temperature $\beta$ in the $q=2$ complete-graph Potts model across system sizes $N$ (colored curves). (a)~Disordered side ($\beta < \beta_c$): $G_{\beta\beta}$ versus $(\beta_c - \beta)/\beta_c$ on logarithmic scales; the dashed line shows a $(\beta_c - \beta)^{-2}$ guide as $\beta \to \beta_c^-$. (b)~Ordered side ($\beta > \beta_c$): $G_{\beta\beta}/N$ versus $(\beta - \beta_c)/\beta_c$, collapsing onto a size-independent curve that approaches a constant plateau ($3J^2/8$ as labeled) as $\beta \to \beta_c^+$, indicating extensive scaling away from criticality.}
    \label{fig:Potts_q2_powerlaw}
\end{figure}

To examine the mechanism revealed in Sec.~\ref{Fisher information of a phase coexistence mixture} in an analytically tractable setting, we
consider the $q$-state Potts model on a complete graph, with $q$ possible states $\sigma_i\in\{1,\ldots,q\}$. The Hamiltonian is defined as \cite{wu1982potts}
\begin{equation}
H=-\frac{J}{2N}\sum_{i,j}\delta_{\sigma_i,\sigma_j}
=-\frac{J}{2N}\sum_{a=1}^{q}N_a^2,
\end{equation}
where $J$ is the coupling strength, $N_a$ is the number of spins in state $a$ and
$\sum_a N_a=N$. The complete-graph Potts model exhibits a continuous
transition for $q=2$ and a discontinuous transition for $q\geq 3$
in the thermodynamic limit. Given the Hamiltonian depends on a spin configuration only through the occupation numbers \(N_a\), we therefore introduce the macroscopic variables
\begin{equation}
    x_a=\frac{N_a}{N},\qquad \sum_{a=1}^{q}x_a=1,
\end{equation}
where \(x_a\) denotes the fraction of spins in state \(a\). The Hamiltonian then becomes
\begin{equation}
    H(\boldsymbol{x})=-\frac{JN}{2}\sum_{a=1}^{q}x_a^2.
    \label{eq:potts_H_SM}
\end{equation}
Thus, the probability of the equilibrium macrostate \(\boldsymbol{x}\) is
\begin{equation}
    P(\boldsymbol{x}|\beta)
=
\frac{N!}{\prod_{a=1}^{q}N_a!}
\frac{\exp\left[\frac{\beta JN}{2}\sum_{a=1}^{q}x_a^2\right]}
{Z_N(\beta)},
\end{equation}
where \(Z_N(\beta)\) is the partition function. Applying Stirling's approximation in the thermodynamic limit gives the large-deviation form
\begin{equation}
    P(\boldsymbol{x}|\beta)\asymp
\exp[-NI(\boldsymbol{x};\beta)],
\end{equation}
with the rate function defined as 
\begin{equation}
    I(\boldsymbol{x};\beta)
=
\sum_{a=1}^{q}x_a\ln x_a
-\frac{\beta J}{2}\sum_{a=1}^{q}x_a^2
+C(\beta).
\label{eq:rate_function_raw}
\end{equation}
Here \(C(\beta)\) is a normalization factor independent of \(\boldsymbol{x}\). The thermodynamically stable equilibrium macrostates correspond to the global minima of \(I(\boldsymbol{x};\beta)\), while local minima describe metastable macrostates. In this model, we relate Fisher information of the inverse-temperature parameter $\beta$ to energy fluctuations through the fluctuation-dissipation theorem (FDT):
\begin{equation}
G_{\beta\beta}
=\frac{\partial^2\ln Z}{\partial\beta^2}
=\operatorname{Var}(H).
\label{eq:FDT}
\end{equation}

Substituting the macrostate-dependent Hamiltonian Eq.~\ref{eq:potts_H_SM}, the Fisher information can be evaluated exactly from the macrostate distribution without loss of information,
\begin{equation}
    G_{\beta\beta}
=\frac{J^2N^2}{4}
\operatorname{Var}_{\beta}\left(\sum_{a=1}^{q}x_a^2\right)
\end{equation}

\subsection{$q=2$: Continuous transition}

For $q=2$, the complete-graph Potts model is equivalent to the
Curie--Weiss Ising model, with  the critical point being $\beta_c J=2$ \cite{ellis1978statistics}. We parameterize the occupation fractions as
\begin{equation}
    x_1=\frac{1+m}{2},\qquad
x_2=\frac{1-m}{2},
\end{equation}
where \(m\) is the magnetization. Substituting this parameterization into the rate function Eq.~\ref{eq:rate_function_raw} and expanding around the disordered state \(m=0\) yields
\begin{equation}
    I(m;\beta)
=
I(0;\beta)
+\frac{1}{2}\left(1-\frac{\beta J}{2}\right)m^2
+\frac{m^4}{12}
+O(m^6)
\end{equation}
\subsubsection{$\beta=\beta_c$}
At the critical point $\beta = \beta_c$, the quadratic coefficient vanishes and the leading contribution to the rate function is quartic. The macrostate distribution $P(m|\beta)$ therefore takes the form
\begin{equation}
P(m|\beta_c)\propto
\exp\left(-\frac{Nm^4}{12}\right).
\end{equation}
This implies typical critical fluctuations \(m\sim N^{-1/4}\). FDT further gives the Fisher information
\begin{equation}
    G_{\beta\beta}
=\frac{J^2N^2}{16}\operatorname{Var}(m^2)
\sim N.
\end{equation}
Thus, for the complete-graph \(q=2\) Potts model, the Fisher information at the continuous critical point scales linearly with system size.

\subsubsection{$\beta<\beta_c$}
The asymptotic behavior on either side of the critical point can also be obtained from the Landau rate function. For $\beta<\beta_c$, the quartic term is negligible and the distribution reduces to a Gaussian
\begin{equation}
P(m|\beta)\propto
\exp\left[-\frac{N}{2}\left(1-\frac{\beta J}{2}\right)m^2\right].
\end{equation}
The corresponding Gaussian fluctuations yield
\begin{equation}
G_{\beta\beta}\simeq
\frac{1}{2(\beta_c-\beta)^2},
\qquad \beta\to\beta_c^-,
\end{equation}

\subsubsection{$\beta>\beta_c$}
For $\beta>\beta_c$, $\partial I/\partial m = 0$ gives $$\left(1-\frac{\beta J}{2}\right)m + \frac{m^3}{3} = 0,$$ whose non-zero solutions are two symmetric minima
\begin{equation}
m^*_\pm=\pm\sqrt{\frac{3}{2}(\beta J-2)}.
\end{equation}
Expanding the rate function around either minimum (here $m^*>0$ with $m=m^*+\delta m$) and retaining terms to second order
\begin{equation}
\begin{aligned}
I(m^*+\delta m;\beta)
&= I(0) + \frac{1}{2}\left(1-\frac{\beta J}{2}\right)(m^*+\delta m)^2 \\
&\quad + \frac{1}{12}(m^*+\delta m)^4 \\
&\simeq I(m^*;\beta) + \frac{1}{2}(\beta J - 2)(\delta m)^2.
\end{aligned}
\end{equation}
so the distribution is Gaussian in $\delta m$:
\begin{equation}
P(\delta m|\beta)\propto\exp\left[-\frac{N(\beta J-2)}{2}(\delta m)^2\right].
\end{equation}
Since $m^2\simeq(m^*)^2+2m^*\delta m$ to leading order,
\begin{equation}
\operatorname{Var}(m^2)
\simeq 4(m^*)^2\langle(\delta m)^2\rangle =4(m^*)^2 \cdot \frac{1}{N(\beta J-2)}
=\frac{6}{N}.
\end{equation}
Substituting into $G_{\beta\beta}=\frac{J^2N^2}{16}\operatorname{Var}(m^2)$ yields
\begin{equation}
G_{\beta\beta}\simeq\frac{3}{8}J^2N,\qquad\beta\to\beta_c^+.
\end{equation}

Our numerical results agree with these analytical predictions, as shown in Fig.~\ref{fig:Potts_q2_powerlaw}: $G_{\beta\beta}$ follows the $(\beta_c - \beta)^{-2}$ divergence approaching $\beta_c^-$ [Fig.~\ref{fig:Potts_q2_powerlaw}(a)], while $G_{\beta\beta}/N$ collapses across system sizes and approaches a constant plateau as $\beta \to \beta_c^+$ [Fig.~\ref{fig:Potts_q2_powerlaw}(b)].

\subsection{$q=3$: Discontinuous transition}
For $q=3$, we consider the symmetric ordered branch
\begin{equation}
    x_1=\frac{1+2m}{3},\qquad
x_2=x_3=\frac{1-m}{3},
\end{equation}
where \(m=0\) represents the disordered state and \(m>0\) represents an ordered state with one preferred Potts state. This parameterization describes the symmetric ordered branch; the transition point is determined by comparing its minima with the disordered minimum. Along this branch, the rate function becomes
\begin{equation}
    \begin{aligned}
I(m;\beta)
={}&\frac{1+2m}{3}\ln\frac{1+2m}{3}
+\frac{2(1-m)}{3}\ln\frac{1-m}{3}\\
&-\frac{\beta J}{6}(1+2m^2)+C(\beta).
\end{aligned}
\end{equation}
At a first-order transition, the ordered and disordered states become degenerate global minima, requiring both stationarity, $\left.\partial_m I\right|_{m=m_o}=0$, and equal rate, $I(m_o;\beta_c)=I(0;\beta_c)$. Solving these conditions yields $\beta_c J = 4\ln 2$ and $m_o = \frac{1}{2}$ (with $m_d = 0$ for the disordered minimum)~\cite{wu1982potts}. Since the energy density along this branch is $e(m) = H(m)/N = -\frac{J}{6}(1+2m^2)$, the two coexisting phases have energy densities
\begin{equation}
    e_d = -\frac{J}{6},\qquad e_o = -\frac{J}{4},
\end{equation}
giving an energy-density jump $\Delta e = e_d - e_o = \frac{J}{12}$.

Near coexistence, the steady state is a mixture of the two macroscopically distinct phases with ordered-phase weight $w(\beta)$ and mean energies $E_{o,d} = N e_{o,d}$. By the law of total variance and the FDT $G_{\beta\beta} = \operatorname{Var}(H)$, the FIM decomposes into intraphase fluctuations and an inter-phase coexistence term:
\begin{equation}
    G_{\beta\beta} = w\operatorname{Var}_o(H) + (1-w)\operatorname{Var}_d(H) + w(1-w)(E_o - E_d)^2.
\end{equation}
While the intraphase variance terms scale as $O(N)$, the inter-phase term scales as $O(N^2)$ because $E_o - E_d = -N\Delta e$:
\begin{equation}
    G_{\beta\beta}^{\mathrm{mix}} = N^2 (\Delta e)^2 w(1-w).
\end{equation}
Evaluated at equal phase weights $w = 1/2$, this leading contribution reaches $\frac{N^2(\Delta e)^2}{4} = \frac{J^2}{576}N^2$. Neglecting subleading $O(N)$ intraphase fluctuations in the large-$N$ limit, the FIM peak scales as
\begin{equation}
    G_{\beta\beta}^{\max} \simeq \frac{J^2}{576}N^2 \qquad (q=3),
\end{equation}
in agreement with numerical results showing that $G_{\beta\beta}^{\max}/N^2$ converges to $J^2/576$.

Finally, this result links the Potts benchmark to the general two-phase large-deviation analysis in Sec.~\ref{Fisher information of a phase coexistence mixture}. For parameter $\mu = \beta$, the slope of the rate-function difference at coexistence satisfies $|\varphi'(\beta_c)| = |\Delta e|$, so the general prediction $G_{\beta\beta}^{\mathrm{mix}} \simeq \frac{N^2}{4}[\varphi'(\beta_c)]^2$ reproduces $\frac{J^2}{576}N^2$ and attributes the $N^2$ peak scaling directly to the latent-heat / energy-density discontinuity across coexisting phases.

\bibliographystyle{unsrt}
\bibliography{mybib}